\documentclass[letterpaper]{article}
\usepackage{float}
\usepackage{placeins}

\usepackage[T1]{fontenc}

\usepackage[T1]{fontenc}
\usepackage{geometry}
\usepackage{setspace}
\usepackage{caption}
\usepackage{soul}
\usepackage{xcolor}

\usepackage{multirow}

\usepackage[style = chem-acs, maxbibnames = 999]{biblatex}
\usepackage{graphicx}
\usepackage{float}
\usepackage{booktabs}
\newfloat{scheme}{htbp}{los}
\floatname{scheme}{Scheme}
\floatname{chart}{Chart}
\newfloat{graph}{htbp}{loh}
\usepackage{adjustbox}

\usepackage{chemformula} % Formulas using \ch{}
\usepackage[version = 4]{mhchem} % Formulas using \ce{}

\usepackage{authblk}
\author[1]{Diego López-Alcalá}
\author[1]{Alberto M. Ruiz}
\author[1]{José J. Baldoví*}
\affil[1]{Instituto de Ciencia Molecular, Universitat de València, Catedrático José Beltrán 2, 46980 Paterna, Spain}

\title{Chemical Control of Compensated Ferrimagnetism in Perovskite-Like Metal–Organic Frameworks}
\date{}
\begingroup
\footnotetext[1]{E-mail: j.jaime.baldovi@uv.es}      % Vincula el correo a la daga (†)
\endgroup
\vspace{-2em}

\begin{document}

\maketitle

\begin{abstract}
  Fully compensated ferrimagnets (FC-FiMs), which combine zero net magnetization with spin-polarized electronic bands, are promising candidates for spintronics. Molecular frameworks have recently been proposed as platforms to realize such states, as exemplified by Cr(pyz)$_3$ (pyz = pyrazine), an FC-FiM that orders magnetically well above room temperature. Here, we introduce a general chemical design strategy to control fully compensated ferrimagnetism in the perovskite-like M(pyz)$_3$ family through ion intercalation, metal substitution and ligand substitution. Using first-principles calculations and atomistic spin dynamics simulations, we show that the magnetic properties of these frameworks are governed by the interplay between the electron configuration of the metal and the reduction state of the pyz sublattice. Replacing Cr with V removes one electron per formula unit and breaks the magnetic compensation, whereas Li intercalation in the pores adds one electron to the framework. On this basis, LiV(pyz)$_3$ emerges as an FC-FiM with spin-polarized bands and a magnetic ordering temperature of 370 K, whose band gap (0.15 eV) is an order of magnitude smaller than that of Cr(pyz)$_3$ (1.7 eV). Furthermore, a screening of ligands with extended $\pi$ conjugation that preserve the lattice symmetry identifies new Cr(L)$_3$ frameworks that retain the magnetic compensation while reducing the band gap. Finally, we show that LiV(pyz)$_3$ sustains fully spin-polarized charge transport upon electron doping despite its vanishing net magnetization, with the sign of the spin polarization selected by the type of charge carrier. This work establishes the electron count of the redox-active scaffold as the key design parameter of radical-bridged compensated ferrimagnets, enabling the rational design of stray-field-free molecular magnets for next-generation spintronic devices.
\end{abstract}

\section*{Keywords}

Fully compensated ferrimagnetism; metal--organic frameworks; redox non-innocent ligands; intercalation; spintronics; first-principles calculations
\newpage

\section{Introduction}

Metal–organic frameworks (MOFs) have emerged as a versatile platform for the design of functional materials, owing to their modular architectures and extensive chemical tunability,\supercite{mof_intro1,mof_intro2} leading to their recognition with the Nobel Prize in Chemistry in 2025. In particular, magnetic MOFs have attracted increasing interest due to the possibility of tailoring their magnetic properties through rational chemical design.\supercite{thorarins,magn_mof_intro1,magn_mof_intro2} Their structures, composed of metal centers connected through organic linkers, provide multiple degrees of freedom to control the coordination environment, electronic configuration and magnetic interactions within the framework. This combination of structural flexibility and electronic tunability makes magnetic MOFs particularly attractive for exploring new approaches to the design of molecule-based magnets. However, the spatial separation of the spin carriers imposed by the organic linkers and the low concentration of magnetic centers generally leads to weak magnetic interactions, so that the vast majority of MOFs order magnetically only at low temperatures.\supercite{thorarins,miller2011magnetically} In this context, above-room-temperature magnetic order in molecule-based materials has been restricted to a few benchmark systems.\supercite{v_tcne,pedersen_science,pedersen2026_natchem} In addition, most coordination solids are electrical insulators, which further limits their integration into electronic and spintronic devices.\supercite{dinca_electrically} Overcoming these limitations while retaining the chemical versatility of MOFs remains a central challenge in the field.

From a functional perspective, magnets with vanishing net magnetization are particularly appealing for spintronics, as they minimize stray magnetic fields while retaining the potential for fast magnetic dynamics.\supercite{jungwirth2016antiferromagnetic,baltz2018antiferromagnetic} Unlike conventional antiferromagnets (AFMs), altermagnets and fully compensated ferrimagnets (FC-FiMs) can exhibit spin-polarized electronic bands despite their vanishing net magnetization. While altermagnets, recently established as a distinct class of magnetic order, exhibit momentum-dependent spin splitting arising from symmetry-related equivalent sublattices,\supercite{smejkal2022beyond,smejkal2022emerging} FC-FiMs achieve spin compensation between magnetically inequivalent sublattices.\supercite{van1995half,ferrimagnetic_spintronics} MOFs have recently been proposed as promising hosts for both types of order.\supercite{dla_perspective,dla_jacs_1,dla_jacs_2,che_chemsci,zhao2026chemical,che2026precision,che2026noninnocent,miller2026unconventional} Remarkably, Aribot et al. recently demonstrated that the three-dimensional (3D) framework Cr(pyz)$_3$ (pyz = pyrazine), in which the redox non-innocent pyz ligands are fully reduced to pyz$^{\cdot-}$ radicals, behaves as a persistent FC-FiM with magnetic order well above room temperature.\supercite{pedersen2026_natchem} Structurally, Cr(pyz)$_3$ adopts a cubic ReO$_3$-type architecture, which can be regarded as an \textit{A}-site-deficient analogue of the perovskite \textit{ABX}$_3$ structure, with the metal centers and pyrazine ligands occupying the \textit{B} and \textit{X} sites, respectively. This arrangement leaves an empty \textit{A}-site cavity within the framework, providing an additional degree of freedom for chemical functionalization.\supercite{ReO3_review}

In radical-bridged frameworks, the distribution of electrons between the metal centers and the redox-active ligand scaffold dictates both the magnetic and the electronic properties. This electronic configuration is set by the relative energies of the metal $d$ and ligand $\pi^*$ orbitals.\supercite{cliffe_com} In the series of layered MCl$_2$(pyz)$_2$ coordination polymers, the choice of metal alone switches the ground state from an AFM insulator with V(II) centers and a neutral pyz scaffold to a ferrimagnetic molecular conductor with Cr(III) centers and a mixed-valence pyz$^0$/pyz$^{\cdot-}$ scaffold, and further to a correlated metal for M = Ti.\supercite{pedersen_natcomm,pedersen2018_natchem} Similarly, the Cr(II)/pyz$^0$ and Cr(III)/pyz$^{\cdot-}$ configurations can be interconverted in Cr(pyz)$_2$X$_2$ (X = Br, I) by tuning the axial ligand field, switching the magnetic response and changing the conductivity by up to five orders of magnitude.\supercite{pedersen_chem} Recently, the MCl$_2$(pyz)$_2$ family has been further extended to 4d metals.\supercite{pedersen_jacs_mo,pedersen_nb} Furthermore, chemical lithiation of CrCl$_2$(pyz)$_2$ yields Li-containing Cr(II)(pyz$^{\cdot-}$)$_2$ layers that order magnetically up to 515 K.\supercite{pedersen_science,huang2023chemical} Notably, the loss of ligand mixed valence renders these reduced layers electrically insulating. These examples illustrate a general trade-off in radical-bridged coordination solids, where exact compensation is associated with a single-valent pyz$^{\cdot-}$ sublattice whose spin matches that of the metal sublattice, whereas charge transport has been linked to ligand mixed valence. Consistently, Cr(pyz)$_3$ is highly insulating, as revealed by electrical resistance measurements.\supercite{pedersen2026_natchem} However, the rational chemical design of the \textit{A}, \textit{B} and \textit{X} sites of M(pyz)$_3$ frameworks remains largely unexplored as a systematic route to tune their electronic and magnetic properties, representing a promising strategy to reconcile magnetic compensation with charge transport.

In this work, we demonstrate that the electron count of the ligand scaffold governs both electronic and magnetic properties in the M(pyz)$_3$ family (M = Cr, V). Furthermore, we establish that these properties can be rationally adjusted through metal and ligand substitution as well as cation intercalation. By means of first-principles calculations, we rationalize the ground state of these frameworks through a simple electron-counting rule, whereby exact compensation of a $d^3$ metal center requires a fully reduced pyz$^{\cdot-}$ sublattice. Following this rule, replacing Cr with V yields a mixed-valence ferrimagnetic material, whereas Li intercalation completes the reduction of the pyz scaffold in LiV(pyz)$_3$, which is isoelectronic with Cr(pyz)$_3$, restoring exact magnetic compensation and opening a narrow band gap of 0.15 eV. Conversely, the same strategy drives Cr(pyz)$_3$ into an uncompensated ferrimagnetic state. Atomistic spin dynamics simulations based on the calculated exchange interactions further show that LiV(pyz)$_3$ retains a high magnetic ordering temperature of 370 K. We then evaluate the charge transport properties of the family within the semiclassical Boltzmann formalism, where we show that fully spin-polarized currents are accessible. Finally, we extend this approach to the \textit{X} site and show that replacing pyz with other redox non-innocent ditopic ligands preserves exact compensation and framework topology while tuning the band gap through the nature of the radical sublattice. Together, these results identify the \textit{A} and \textit{B} sites as switches of the electron count and the \textit{X} site as a tuning knob of the band gap, establishing perovskite-like M(pyz)$_3$ frameworks as a chemically programmable platform for compensated magnets with spin-polarized transport.

\section{Results and discussion}

\begin{figure}[H]
    \centering
    \adjustbox{trim=0cm 4.0cm 6.5cm 0cm, clip}{%
        \includegraphics[width=0.8\textwidth]{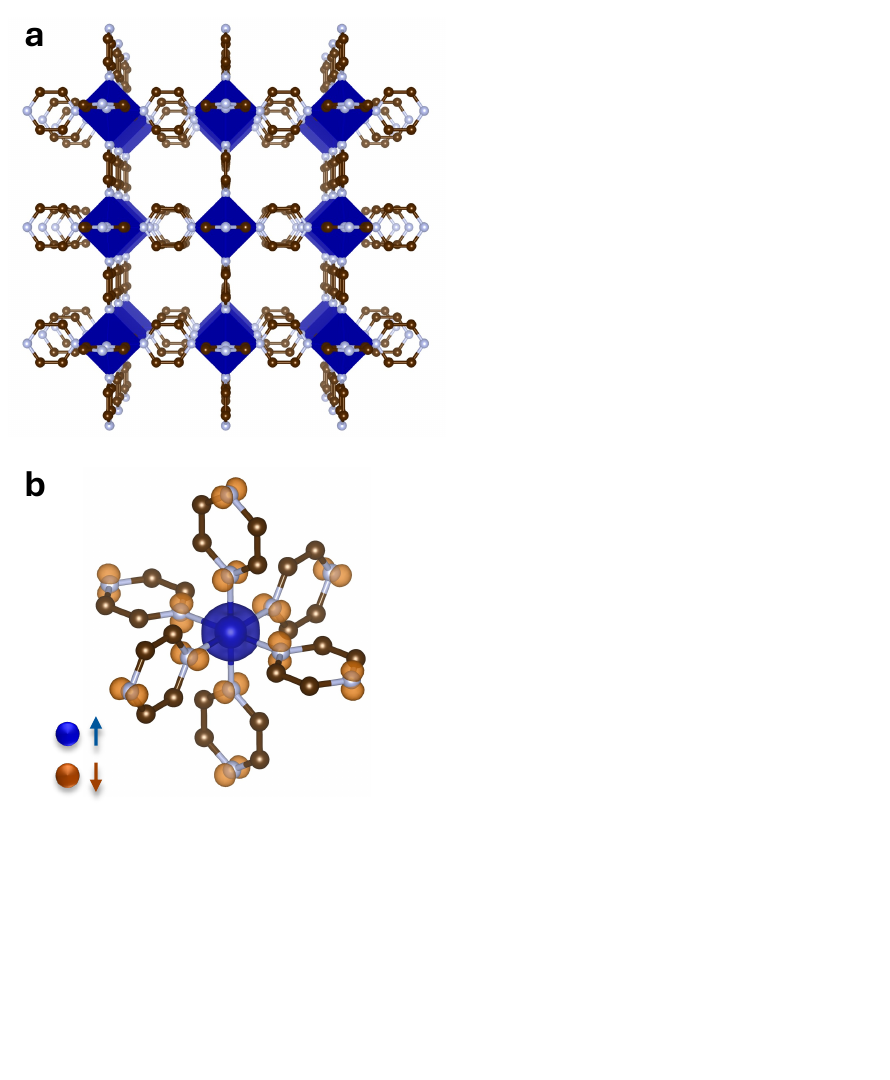}%
    }
    \caption{(a) Crystal structure and (b) calculated spin density of Cr(pyz)$_3$. Color code: blue (Cr), brown (C) and cyan (N). H atoms are omitted for clarity.}
    \label{fig:figure1}
\end{figure}

Cr(pyz)$_3$ crystallizes in the cubic space group \textit{Pm$\bar{3}$} (No. 200), featuring metal centers octahedrally coordinated by ditopic pyz ligands (Figure \ref{fig:figure1}a). This ReO$_3$-type framework gives rise to a highly symmetric 3D coordination network, providing an extended connectivity through which electronic and magnetic interactions can propagate.\supercite{ReO3_review} Our density functional theory (DFT) calculations yield a cubic lattice parameter of 7.046~\AA{}, in close agreement with the experimental value of 7.032~\AA{}.\supercite{pedersen2026_natchem} The magnetic coupling between Cr(III) centers and pyz$^{\cdot-}$ radical ligands is driven by the interaction between the partially occupied $t_{2g}$ orbitals of Cr and the semioccupied molecular orbitals (SOMOs) of the ligands. Such metal–radical interactions can give rise to particularly strong AFM exchange, as previously demonstrated in Cr–pyrazine complexes, where the substantial overlap between metal-centered $3d$ orbitals and ligand-centered $\pi^*$ orbitals has been identified as a key factor governing the exchange strength.\supercite{metal_radical_AFM_dft} The calculated spin density of Cr(pyz)$_3$ (Figure \ref{fig:figure1}b) illustrates this interaction, showing antiparallel spin density on the Cr centers and on the pyz ligands. This AFM interaction results in an exact balance between the two magnetic sublattices, $S = \mathrm{Cr}(\uparrow\uparrow\uparrow) - \mathrm{pyz}^{\cdot-}(\downarrow)\cdot 3 = 0$, which gives rise to the FC-FiM ground state of Cr(pyz)$_3$.

\begin{figure}[H]
    \centering
    \adjustbox{trim=0cm 0.0cm 0cm 0cm, clip}{%
        \includegraphics[width=0.8\textwidth]{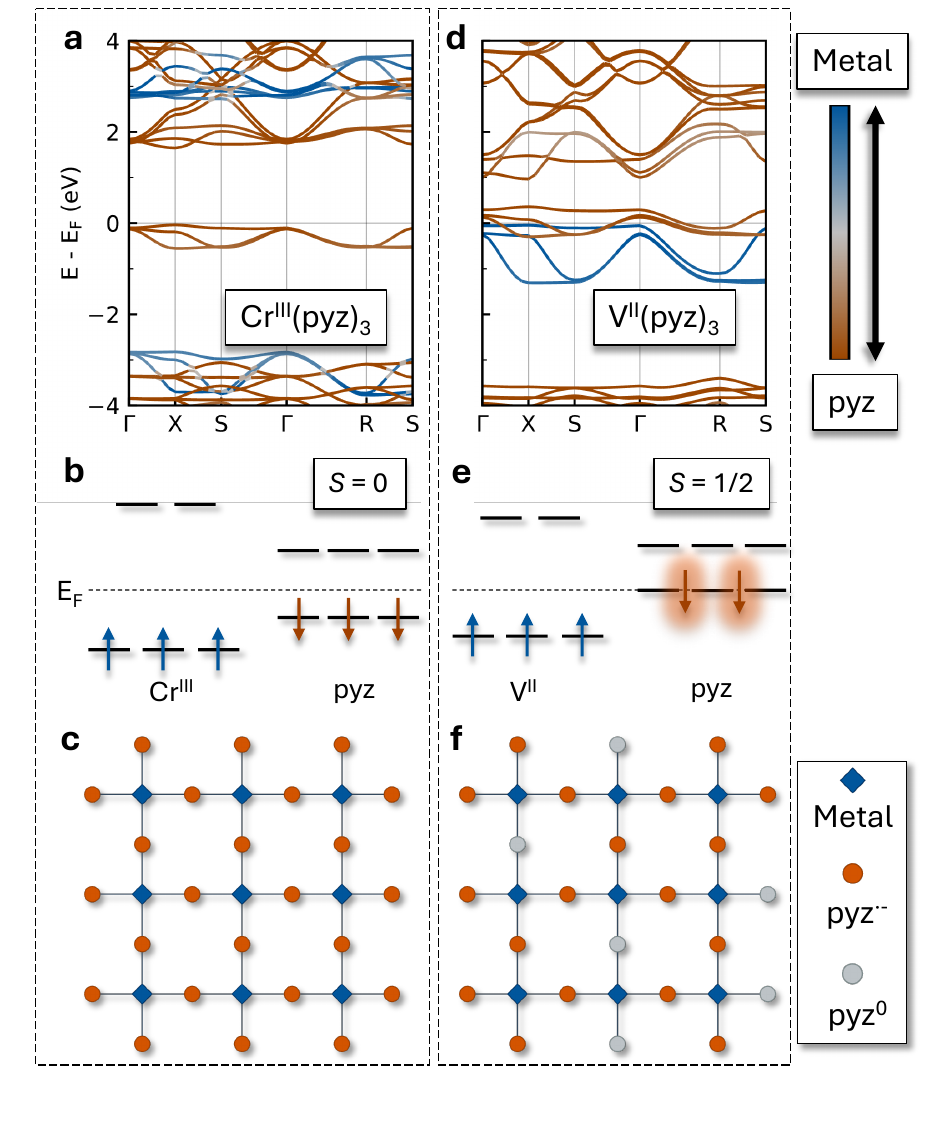}%
    }
    \caption{(a) Calculated electronic band structure using HSE06 functional, (b) frontier orbital occupancy and (c) schematic representation of pyz$^0$/pyz$^{\cdot-}$ in Cr(pyz)$_3$. (d--f) Corresponding results for V(pyz)$_3$.}
    \label{fig:figure2}
\end{figure}

The interplay between the energy-level alignment and the occupation of the frontier orbitals in Cr(pyz)$_3$ results in a sizeable electronic band gap of 1.7 eV (Figures \ref{fig:figure2}a and b). This value is consistent with the highly insulating character observed experimentally.\supercite{pedersen2026_natchem} Despite its FC-FiM ground state, such a large band gap represents a significant limitation for its integration into practical spintronic devices, particularly those relying on efficient charge injection and transport. A relevant precedent is the layered coordination solid CrCl$_2$(pyz)$_2$, which exhibits a room-temperature electrical conductivity of 32 mS cm$^{-1}$.\supercite{pedersen2018_natchem} This relatively high conductivity has been associated with a mixed-valence electronic configuration involving a partially reduced ligand scaffold (pyz$^0$/pyz$^{\cdot-}$), highlighting the redox non-innocence of the ligands as a key factor governing the magnetic and electronic properties. In this context, a viable strategy to tune the electron count of the framework requires the rational substitution of the metal center at the \textit{B} site. Accordingly, we replace Cr with V, which preserves the cubic \textit{Pm$\bar{3}$} symmetry and only slightly reduces the unit-cell volume (0.98\%). In V(pyz)$_3$, we identify V(II) centers, accompanied by a 1:2 ratio of pyz$^0$ to pyz$^{\cdot-}$ ligands. This configuration comprises three unpaired electrons on V and two unpaired electrons distributed over the pyz ligands, aligned antiparallel to the V spins. Consequently, the total spin is $S = \mathrm{V}(\uparrow\uparrow\uparrow) - \mathrm{pyz}^{\cdot-}(\downarrow)\cdot 2 = 1/2$, yielding a net magnetic moment of 1 $\mu_B$ per formula unit. The different behavior of Cr(pyz)$_3$ and V(pyz)$_3$ can be rationalized by a simple electron-counting argument. In both compounds the metal center adopts a $d^3$ configuration, so exact compensation requires three pyz$^{\cdot-}$ radicals, \textit{i.e.} six valence electrons per formula unit shared between the metal and the ligand scaffold. This condition is fulfilled by Cr, whereas V provides only five, leaving one pyz ligand neutral. This assignment is consistent with the observation of V(II) in VCl$_2$(pyz)$_2$, where the $t_{2g}^3$ configuration is retained and no electron transfer to the pyz ligands takes place.\supercite{pedersen_natcomm,dla_nanomat}

This mixed-valence scenario across the pyz scaffold gives rise to a gapless ground state in V(pyz)$_3$, where partially occupied ligand-derived bands cross the Fermi energy as a consequence of the fractional occupation of the pyz frontier orbitals (Figures \ref{fig:figure2}d and e). This electronic configuration enables the coexistence of ligand-centered magnetic moments and itinerant electronic states. The electronic properties of M(pyz)$_3$ can be further understood in the context of related pyz-based coordination frameworks, where the electronic state of the ligand scaffold plays a key role in determining the transport properties.\supercite{mixed_valence_comment,mixed_valence_review} While the singly occupied pyz$^{\cdot-}$ frontier orbitals in Cr(pyz)$_3$ give rise to a sizeable band gap, the mixed-valence configuration in V(pyz)$_3$ leads to partially occupied ligand-derived bands crossing the Fermi level, resulting in a gapless ground state. These single- and mixed-valence configurations of the pyz scaffold are schematically depicted in Figures \ref{fig:figure2}c and f, respectively. We note that, in mixed-valence pyz frameworks, charge localization and a disordered distribution of pyz$^0$ and pyz$^{\cdot-}$ can lead to local symmetry breaking and narrow-gap semiconducting behavior, as recently observed in Mo(pyz)$_2$I$_2$.\supercite{pedersen_jacs_mo} The gapless character of V(pyz)$_3$ should therefore be understood within the band picture, signaling a substantially enhanced conductivity with respect to Cr(pyz)$_3$.

\begin{figure}[H]
    \centering
    \adjustbox{trim=0cm 0.0cm 0cm 0cm, clip}{%
        \includegraphics[width=0.8\textwidth]{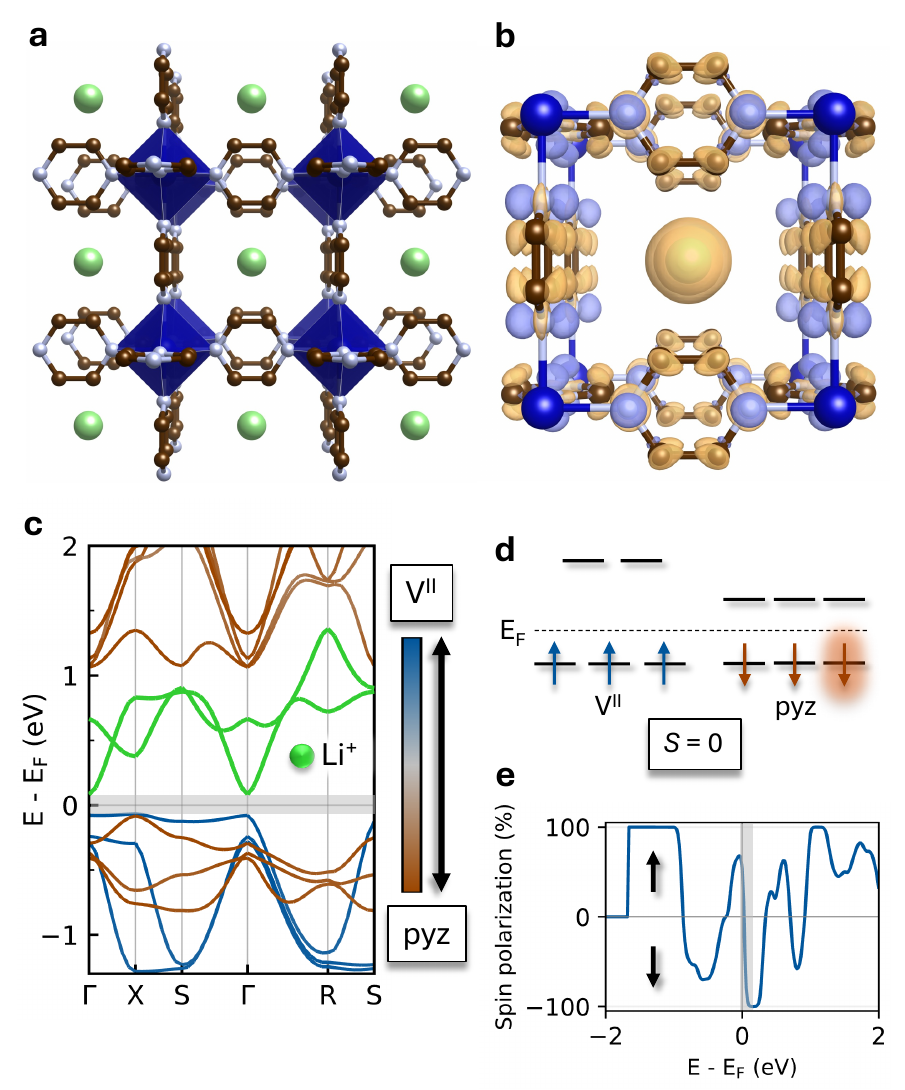}%
    }
    \caption{(a) Crystal structure of Li-intercalated V(pyz)$_3$. (b) Charge density difference upon Li intercalation. Color code: blue (orange) represents charge accumulation (depletion). (c) HSE06 calculated electronic band structure, (d) schematic representation of frontier orbital occupation and (e) spin polarization of the electronic states in LiV(pyz)$_3$.}
    \label{fig:figure3}
\end{figure}

We next explore cation intercalation at the vacant \textit{A} site of the M(pyz)$_3$ framework. The metal--ligand connectivity and the orientation of the pyz rings define a cavity large enough to accommodate Li$^+$ cations without significant structural rearrangements (Figure \ref{fig:figure3}a), with unit-cell volume contractions of only 0.43\% and 0.66\% for LiCr(pyz)$_3$ and LiV(pyz)$_3$, respectively.
In both Cr(pyz)$_3$ and V(pyz)$_3$, each Li atom donates one electron to the framework, which occupies the lowest unoccupied states of predominant ligand character. This is clearly reflected in the charge density difference upon Li intercalation (Figure \ref{fig:figure3}b), which reveals that the additional electron is primarily accommodated by the N-centered $p_z$ orbitals of the pyz ligands. Accordingly, Li intercalation redistributes the spin density across the metal and ligand sublattices, thereby modifying the electronic and magnetic properties of the framework. In LiV(pyz)$_3$, the additional electron occupies the ligand-derived states and couples antiparallel to the pre-existing V-centered magnetic moments. This electron transfer reduces the remaining neutral pyz ligand to pyz$^{\cdot-}$, eliminating the mixed valence and yielding a fully reduced pyz scaffold. As a result, the partially occupied ligand-derived bands are removed from the Fermi level, opening a small band gap of 0.15 eV at the HSE06 level (Figure \ref{fig:figure3}c). A similar gap opening upon electron doping, which reduces rather than enhances conductivity, has been reported in certain metal oxides, where the added electrons convert part of the lowest unoccupied band into occupied valence states.\supercite{antidoping} Importantly, this redistribution also restores exact compensation between the metal and ligand magnetic sublattices, yielding a net magnetic moment of 0 $\mu_B$ per formula unit (Figure \ref{fig:figure3}d), analogous to the magnetic configuration found in pristine Cr(pyz)$_3$, with which LiV(pyz)$_3$ is isoelectronic. Li intercalation thus turns V(pyz)$_3$ into an FC-FiM state with strongly spin-polarized electronic bands (Figure \ref{fig:figure3}e) and a narrow band gap of only 0.15 eV, substantially smaller than the 1.7 eV gap of pristine Cr(pyz)$_3$.

Li intercalation in Cr(pyz)$_3$, in turn, induces the opposite electronic and magnetic response, driving a transition from the insulating FC-FiM to a gapless ferrimagnetic state. This transition originates from the occupation of an additional state with predominant spin-up pyz character. The added electron couples antiparallel to the spin-down electron occupying a ligand SOMO, thereby modifying the spin configuration of the pyz magnetic sublattice. The pyz sublattice thus carries a net spin of $S=-1$, leading to an uncompensated magnetic state with a total magnetic moment of 1 $\mu_B$ per formula unit in LiCr(pyz)$_3$. Interestingly, this contrasts with Li-reduced Cr--pyz layers, where reduction takes place at the metal and is accompanied by the loss of the axial chloride ligands and a square-planar Cr(II) geometry.\supercite{pedersen_science,huang2023chemical} 

In LiCr(pyz)$_3$, the Cr(III) configuration is retained even when Jahn--Teller distortions of a potential Cr(II) center are allowed (see Supporting Information Section S3), consistent with the strong ligand field of the homoleptic CrN$_6$ environment, which stabilizes the $t_{2g}^3$ configuration.\supercite{pedersen_chem} In contrast to LiV(pyz)$_3$, the gapless character of LiCr(pyz)$_3$ arises from bands with a substantial Li contribution crossing the Fermi level (Figure S2). These Li-derived states therefore play a key role in the intercalation-induced gap closure, consistent with previous reports demonstrating the switching of electrical conductivity in MOFs through Li intercalation.\supercite{Li-mof-metaltosemi} Taken together, Li intercalation in M(pyz)$_3$ frameworks induces opposing electronic and magnetic responses depending on the metal center: whereas LiV(pyz)$_3$ acquires an insulating FC-FiM state analogous to Cr(pyz)$_3$, LiCr(pyz)$_3$ develops a gapless ferrimagnetic state reminiscent of V(pyz)$_3$. In terms of electron counting, Li intercalation raises the number of valence electrons per formula unit from five to six in LiV(pyz)$_3$, reaching the compensation condition, and from six to seven in LiCr(pyz)$_3$, exceeding it. This inversion underscores the central role of ligand valence in controlling the coupling between magnetic compensation and charge transport in these materials and identifies the \textit{A} site as a handle to set the electron count of the pyz scaffold independently of the choice of metal.

We further perform \textit{ab initio} molecular dynamics (AIMD) simulations to assess the thermal and dynamical stability of the M(pyz)$_3$ frameworks and their Li-intercalated derivatives (see Supporting Information Section S2). All frameworks preserve their structural integrity along the simulations, with no framework reconstruction. The intercalated Li cations undergo large-amplitude motion within the A-site cavity accompanied by small-angle rotations of the pyz ligands. This indicates that the cavity can readily accommodate the guest cation without distorting the framework. Moreover, the total magnetization is preserved along the trajectories in each specific case. These results show that the magnetic configurations discussed above are robust against thermal fluctuations of the lattice, rather than an artifact of the idealized cubic structure, consistent with their electronic origin in the relative alignment of the metal and ligand frontier levels. 

The strong metal–ligand interactions enabled by the ReO$_3$-type structure of M(pyz)$_3$ frameworks underpin the remarkable magnetic properties experimentally observed in these materials, including persistent magnetism above room temperature in Cr(pyz)$_3$.\supercite{pedersen2026_natchem} Moreover, subsequent studies have shown that the magnetic ordering temperature can be further enhanced through metal substitution, with magnetic hysteresis persisting up to at least 625 K in Mo(pyz)$_3$.\supercite{Mo_pyz} These findings highlight the potential of M(pyz)$_3$ frameworks as robust magnetic materials and motivate a deeper understanding of the underlying exchange interactions. In this context, we investigate the interactions governing the magnetic ground states of M(pyz)$_3$ and their Li-intercalated counterparts, focusing on how Li intercalation modifies the magnetic coupling between the metal centers and the pyz ligands.

Table \ref{tab:magnetic_properties} summarizes the calculated magnetic moments and exchange coupling parameters ($J$) for all the considered structures. Overall, these results are consistent with the electronic configurations discussed above. In particular, the magnetic moments localized on the metal centers remain nearly unchanged upon Li intercalation, whereas the ligand magnetic moments undergo more pronounced variations. This confirms that the additional electron introduced by Li is primarily accommodated by the pyz-derived states, leaving the magnetic configuration of the metal centers largely unaffected. This electronic reorganization is reflected in the decrease of the ligand magnetic moment in LiCr(pyz)$_3$ and its increase in LiV(pyz)$_3$, compared to their pristine counterparts.

\begin{table}[H]
    \centering
    \caption{Calculated magnetic moments and exchange coupling parameters for M(pyz)$_3$ and LiM(pyz)$_3$. $M_M$ and $M_L$ denote the site-projected magnetic moments of the metal center and of the pyz ligands (summed over the three pyz ligands of the formula unit), respectively, while $M_T$ represents the total magnetic moment per formula unit (in $\mu_B$). $J_{ML}$ and $J_{MM}$ correspond to the exchange coupling parameters between metal centers and pyz ligands and between nearest-neighbor metal centers, respectively (in meV).}
    \label{tab:magnetic_properties}
    \begin{tabular}{c c c c c c c}
        \toprule
        Metal & \textit{A}-site & $\mathrm{M}_M$ & $\mathrm{M}_{L}$ & $\mathrm{M}_{T}$ & $J_{ML}$ & $J_{MM}$ \\
        \midrule
        \multirow{2}{*}{Cr} 
        & -- & 2.77 & $-1.54$ & 0 & $-20.78$ & 5.37 \\
        & Li & 2.78 & $-1.40$ & 1 & $-14.01$ & 5.10 \\
        \midrule
        \multirow{2}{*}{V} 
        & -- & 2.25 & $-0.89$ & 1 & $-12.56$ & 4.04 \\
        & Li & 2.33 & $-1.31$ & 0 & $-21.28$ & 4.07 \\
        \bottomrule
    \end{tabular}
\end{table}

For comparison with the nominal spin configurations, the ligand magnetic moments should be considered collectively across the pyz sublattice. For instance, in Cr(pyz)$_3$, the three pyz$^{\cdot-}$ radicals contribute one unpaired electron each, corresponding to a total ligand spin of $S=3/2$. The calculated ligand moment, however, is lower than the nominal spin-only value expected for this configuration. This deviation, which applies to all the structures considered, arises from the delocalized nature of the pyz-centered spin density, which is only partially captured by atom-centered projections in DFT. For the same reason, the sum of the site-projected moments does not reproduce the total magnetization of the cell; $M_T$ is therefore obtained by integrating the spin density over the entire unit cell and it vanishes exactly in the compensated phases.

The changes in the spin population of the pyz sublattice are accompanied by substantial modifications in the metal–ligand exchange coupling ($J_{ML}$), which is the dominant magnetic interaction in these systems and therefore largely determines the Curie temperature ($T_C$). In the pristine frameworks, $J_{ML}$ is 40\% weaker in V(pyz)$_3$ ($-12.56$ meV) than in Cr(pyz)$_3$ ($-20.78$ meV), which follows from the lower spin population of the pyz sublattice in V(pyz)$_3$. With one electron less per formula unit, fewer radical spins are available to couple with the metal centers and therefore $J_{ML}$ decreases. Interestingly, Li intercalation produces opposite trends in $J_{ML}$ for the Cr- and V-based frameworks, with a 33\% decrease in LiCr(pyz)$_3$ and a 69\% increase in LiV(pyz)$_3$, mirroring the changes in the corresponding ligand magnetic moments (9\% decrease and 47\% increase, respectively). As a result, the $J_{ML}$ of LiV(pyz)$_3$ ($-21.28$ meV) becomes comparable to that of Cr(pyz)$_3$, as expected from their identical electron count on the metal and pyz sublattices. In contrast, the metal–metal exchange coupling $J_{MM}$ is comparatively less affected by Li intercalation. This can be understood from the weaker electronic interaction between the metal centers and the intercalated Li states compared with the metal–ligand interactions mediated by the pyz framework.

\begin{figure}[H]
    \centering
    \adjustbox{trim=0cm 0.0cm 0cm 0cm, clip}{%
        \includegraphics[width=0.8\textwidth]{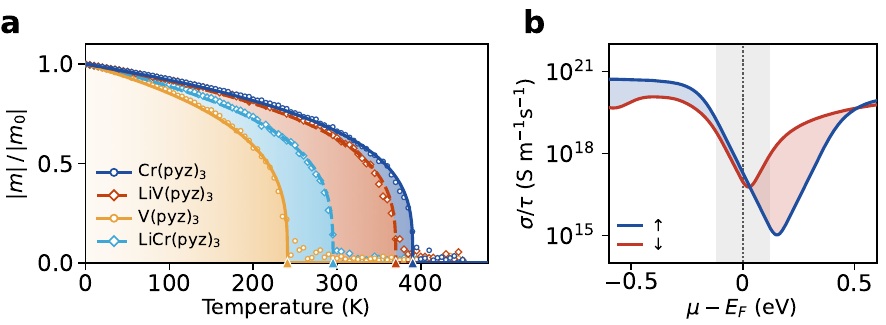}%
    }
    \caption{(a) Temperature dependence of the normalized magnetization of the metal sublattice in M(pyz)$_3$ and LiM(pyz)$_3$ (M = Cr, V) obtained from atomistic spin dynamics simulations, with triangles marking $T_C$. (b) Spin-resolved electrical conductivity of LiV(pyz)$_3$ at 300~K, normalized by the relaxation time ($\sigma/\tau$), as a function of the chemical potential $\mu$, calculated within the semiclassical Boltzmann transport formalism. Blue (red) lines correspond to the spin-up (spin-down) channel and the blue (red) shaded areas indicate the ranges of $\mu$ where the spin-up (spin-down) channel dominates the conductivity. The gray area marks the band gap and the Fermi level (dashed line) is set at mid-gap.}
    \label{fig:figure4}
\end{figure}

We then perform atomistic spin dynamics simulations to assess the effects of metal substitution and Li intercalation on $T_C$ across the M(pyz)$_3$ family of compounds (see Supporting Information Section S4). First, we benchmark our simulations against Cr(pyz)$_3$, obtaining $T_C = 390$ K (Figure \ref{fig:figure4}a). This value is lower than the experimental estimate of $T_C \approx 458$ K,\supercite{pedersen2026_natchem} but consistently captures the above-room-temperature magnetism of Cr(pyz)$_3$. The calculated ordering temperatures are therefore likely to underestimate the experimental values and we focus on their relative trends across the family. Overall, $T_C$ follows the trend in $J_{ML}$: it decreases to 241 and 295 K in V(pyz)$_3$ and LiCr(pyz)$_3$, respectively, the two frameworks with the weakest metal--ligand coupling. Remarkably, LiV(pyz)$_3$ exhibits a $T_C$ of 370 K, comparable to that calculated for Cr(pyz)$_3$, in line with their similar $J_{ML}$ values. This makes LiV(pyz)$_3$ a promising candidate for spintronic applications, combining an FC-FiM ground state with a high ordering temperature and a narrow band gap of only 0.15 eV.

Next, we investigate the electronic transport properties across the M(pyz)$_3$ family. To this end, we employ the semiclassical Boltzmann transport formalism to evaluate the transport properties from the calculated electronic band structures. We focus on LiV(pyz)$_3$, which combines exact magnetic compensation with the narrowest band gap of the family. Figure \ref{fig:figure4}b shows its spin-resolved electrical conductivity as a function of the chemical potential, calculated within the constant relaxation time approximation. Despite the vanishing net magnetization, the two spin channels contribute very differently to charge transport, reflecting the spin polarization of the band edges (Figure \ref{fig:figure3}e). The valence band maxima of both spin channels lie within 25~meV of each other, so that hole doping yields a moderately spin-polarized conductivity, with $P = (\sigma_\uparrow - \sigma_\downarrow)/(\sigma_\uparrow + \sigma_\downarrow) \approx 0.6$. In contrast, the conduction band minimum of the spin-down channel lies about 0.28~eV below that of the spin-up channel and electron doping yields a fully spin-polarized conductivity ($P \approx -1$) over a window of about 0.2~eV. Therefore, LiV(pyz)$_3$ combines zero net magnetization with a fully spin-polarized electron conduction, and the sign of the spin polarization can be selected by the type of charge carrier. Experimentally, such carrier doping could be achieved by electrostatic gating or by small deviations from the Li stoichiometry, which can be controlled through chemical or electrochemical lithiation.\supercite{pedersen_science,huang2023chemical} We note that the constant relaxation time approximation describes band transport and does not account for the charge localization reported in related pyz-based frameworks. For this reason, we discuss the results in terms of the spin polarization $P$, which, unlike the absolute conductivity, does not depend on $\tau$.

\begin{figure}[H]
    \centering
    \adjustbox{trim=0cm 0.0cm 0cm 0cm, clip}{%
        \includegraphics[width=0.8\textwidth]{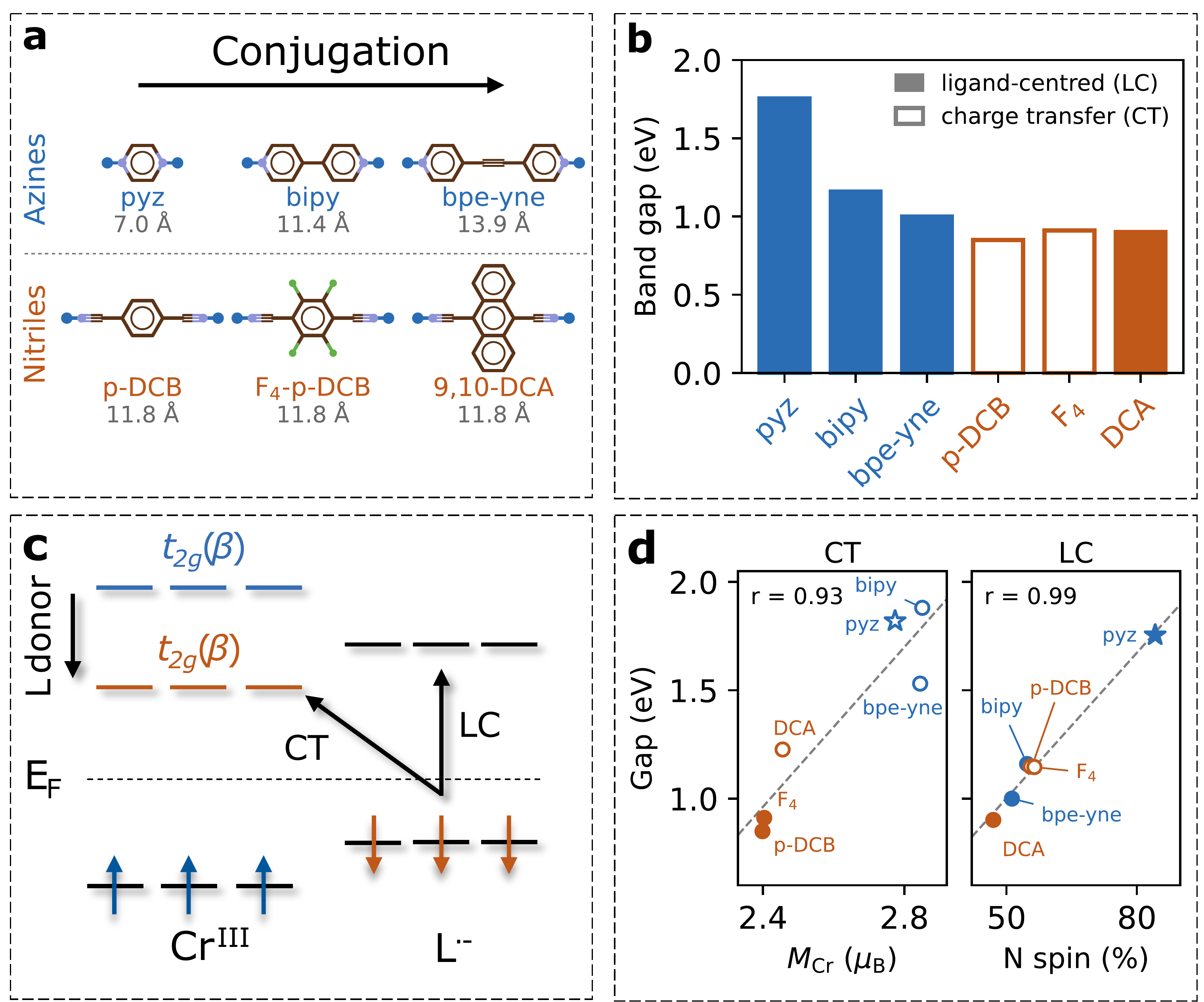}%
    }
    \caption{(a) Ditopic ligands considered at the \textit{X} site of Cr(L)$_3$, grouped into azines (blue) and dinitriles (orange), with the calculated cubic lattice parameter of each framework. (b) HSE06 band gaps of the Cr(L)$_3$ frameworks. Filled and open bars denote band gaps set by ligand-centered (LC) and charge-transfer (CT) excitations, respectively. (c) Schematic energy-level diagram of the two competing excitations. Increasing the donor character of L lowers the empty Cr $t_{2g}$($\beta$) levels and narrows the CT gap. (d) CT gap as a function of the Cr magnetic moment ($M_\mathrm{Cr}$) and LC gap as a function of the fraction of ligand spin density on the N donor atoms. Filled symbols denote the excitation that sets the band gap, stars correspond to Cr(pyz)$_3$ and dashed lines are linear fits.}
    \label{fig:figure5}
\end{figure}

Having established the \textit{A} and \textit{B} sites as handles on the electron count of the framework, we finally consider the \textit{X} site, \textit{i.e.} the bridging organic ligand itself. In contrast to the \textit{A} and \textit{B} sites, replacing pyz by another redox non-innocent ditopic N-donor ligand (L) preserves the magnetic compensation, while changing the chemical nature of the radical sublattice. To identify such ligands, we screen the PubChem database for rigid, planar ditopic N-donors that fit the \textit{mmm} site symmetry of the \textit{Pm$\bar{3}$} lattice and assemble the resulting candidates into Cr(L)$_3$ frameworks (see Supporting Information Section S5). From these candidates, we select five ligands that span two donor families and an increasing degree of $\pi$ conjugation: two extended azines, 4,4$'$-bipyridine (bipy) and 1,2-bis(4-pyridyl)ethyne (bpe-yne), and three aromatic dinitriles, 1,4-dicyanobenzene (p-DCB), its tetrafluorinated analogue (F$_4$-p-DCB) and 9,10-dicyanoanthracene (9,10-DCA) (Figure \ref{fig:figure5}a). 

The resulting Cr(L)$_3$ frameworks retain the cubic \textit{Pm$\bar{3}$} symmetry and the FC-FiM ground state ($M_T = 0$ $\mu_B$ per formula unit), while their band gaps decrease from 1.7 eV in Cr(pyz)$_3$ to 0.85--1.16 eV (Figure \ref{fig:figure5}b) at the HSE06 level. This gap narrowing originates from two distinct excitations at the band edge, each controlled by a different property of the ligand (Figure \ref{fig:figure5}c). The ligand-centered (LC) gap separates the occupied spin-down $\pi^*$ SOMO of L$^{\cdot-}$ from its empty spin-up counterpart, whereas the charge-transfer (CT) gap separates the same SOMO from the empty spin-down $t_{2g}$ orbitals of Cr(III). The band gap is set by the lower of the two and both can be traced back to the calculated spin distribution (Figure \ref{fig:figure5}d). The LC gap scales linearly with the fraction of the ligand spin density located on the coordinating N atoms ($r = 0.99$). Since the splitting of the ligand $\pi^*$ level is driven by the exchange field of the Cr centers acting through the N donors, extending the $\pi$ system delocalizes the radical away from N and narrows the LC gap. This accounts for the decrease along pyz, bipy and bpe-yne, and for 9,10-DCA, whose anthracene core yields the lowest N spin fraction (47\%) and an LC gap of only 0.90 eV. On the other hand, the CT gap correlates with the Cr magnetic moment ($r = 0.93$). The nitrile donors increase the Cr--N covalency, as reflected in the reduction of $M_\mathrm{Cr}$ from 2.77 to 2.40--2.46 $\mu_B$, which lowers the empty $t_{2g}$ levels and brings the CT excitation below the LC one in p-DCB and F$_4$-p-DCB, whose similar band gaps (0.85 and 0.91 eV) indicate that fluorination of the aromatic core has only a minor effect on the band edge. Interestingly, 9,10-DCA departs from this trend: despite its nitrile donors, the extended conjugation of the anthracene core lowers the LC excitation even further, so that its band gap is set by the LC rather than the CT excitation, as in the azines. These trends also bear on the magnetic properties. Since $J_{ML}$ is mediated by the overlap between the Cr $t_{2g}$ orbitals and the ligand spin density on the N donors, the delocalization of the radical away from N that narrows the LC gap is expected to weaken the metal--radical exchange, whereas the increased Cr--N covalency of the nitrile donors may partly counteract this effect. Band-gap engineering at the \textit{X} site may therefore involve a trade-off with the magnetic ordering temperature. Overall, the \textit{X} site acts as a route to tune the electronic properties in this family of coordination frameworks while preserving the magnetic compensation, complementing the \textit{A} and \textit{B} sites, which act as switches of the electron count.

\section{Conclusions}

In summary, we have shown that magnetic compensation and charge transport in perovskite-like M(pyz)$_3$ frameworks are governed by a simple electron-counting rule: exact compensation of a $d^3$ metal center requires a fully reduced pyz$^{\cdot-}$ sublattice. Within this picture, the \textit{B} and \textit{A} sites act as switches of the electron count. Replacing Cr with V removes one electron per formula unit and yields a mixed-valence ferrimagnetic metal, whereas Li intercalation restores the compensation condition in LiV(pyz)$_3$, which combines an FC-FiM ground state with a narrow band gap of 0.15 eV and a $T_C$ above room temperature (370 K). Conversely, the same strategy drives Cr(pyz)$_3$ into an uncompensated metallic ferrimagnetic state. Despite its zero net magnetization, LiV(pyz)$_3$ exhibits a spin-selective charge transport: the spin splitting of its conduction band edges yields a fully spin-polarized conductivity upon electron doping, whereas hole doping favors the opposite spin channel. The \textit{X} site, in turn, provides a continuous handle on the band gap. Extended azines and aromatic dinitriles preserve exact compensation while lowering the gap from 1.7 eV to 0.85--1.16 eV, through ligand-centered or charge-transfer excitations controlled by the spin density on the N donors and by the metal--ligand covalency, respectively. Since chemical and electrochemical lithiation of Cr--pyz coordination solids and the 4\textit{d} analogue Mo(pyz)$_3$ have already been realized, these design principles should be within experimental reach. More broadly, our results establish the electron count of the redox-active scaffold as the key design parameter of radical-bridged compensated ferrimagnets. In the M(pyz)$_3$ family, this parameter can be set independently at the \textit{A}, \textit{B} and \textit{X} sites of the ReO$_3$-type lattice, which allows magnetic compensation, band gap and spin-polarized transport to be tuned within a single structural platform. Together, these results demonstrate that coordination chemistry provides a powerful and versatile route to design compensated ferrimagnets with tunable electronic properties, opening new opportunities for stray-field-free molecular spintronics above room temperature.

\section*{Methods}

Structural relaxations, electronic structures, magnetic configurations and \textit{ab initio} molecular dynamics (AIMD) are performed using the VASP package.\supercite{vasp} We employ the generalized gradient approximation (GGA) with the PBE functional to describe the exchange--correlation energy, together with Grimme's D3 dispersion correction to account for the interactions between adjacent pyz ligands.\supercite{grimme_d3} The projector augmented-wave (PAW) method is used in combination with a plane-wave cutoff of 500~eV. To describe the partially filled 3\textit{d} orbitals of the metal centers at the GGA level, we apply the Hubbard correction\supercite{liechtenstein1995} with $U = 4$~eV and $J = 1$~eV for Cr, and $U = 3$~eV and $J = 1$~eV for V. Since the electronic state of the pyz scaffold is sensitive to the delocalization error of semilocal functionals, electronic band structures, magnetic moments and band gaps are calculated with the hybrid HSE06 functional.\supercite{hse06} Spin-polarized geometry optimizations, including the lattice parameter, are performed in the cubic \textit{Pm$\bar{3}$} unit cell with a Monkhorst--Pack $k$-point mesh of $5\times5\times5$ and a force convergence criterion of {0.01}~eV~\AA$^{-1}$, and HSE06 calculations use a $k$-point mesh of $3\times3\times3$. Total magnetic moments are obtained from the integrated spin density of the unit cell. AIMD simulations are performed for 5~ps with a time step of 1~fs at 100 and 300~K in the canonical (NVT) ensemble with a Nos\'e thermostat (see Supporting Information).

Exchange coupling parameters are calculated with the SIESTA code,\supercite{garcia2020siesta} in order to take advantage of its localized atomic-orbital basis. We use PBE+D3+$U$ (with the $U$ and $J$ values given above) in combination with norm-conserving pseudopotentials, a double-$\zeta$ polarized basis set, a real-space mesh cutoff of 1000~Ry and a $5\times5\times5$ $k$-point mesh. The isotropic exchange interactions $J$ are then extracted with the TB2J code.\supercite{he2021tb2j} The Curie temperatures are obtained from atomistic spin dynamics simulations with the VAMPIRE code,\supercite{evans2014vampire} by fitting the temperature dependence of the metal sublattice magnetization to $|m(T)| = (1 - T/T_C)^{\beta}$.

Maximally localized Wannier functions are constructed from the HSE06 electronic structure using Wannier90,\supercite{wannier90} with the $d$ orbitals of V, the $s$ and $p$ orbitals of C, the $p$ orbitals of N, the $s$ orbitals of H and the $s$ orbitals of Li as the basis, to generate a tight-binding Hamiltonian for spin-dependent transport calculations. Transport calculations are performed within the semiclassical Boltzmann formalism, as implemented in the BoltzWann module,\supercite{boltzwann} in the constant relaxation time approximation with $\tau = 10$~fs at 300~K.

Candidate ligands for the \textit{X} site are retrieved from the PubChem database and filtered according to the electronic and structural rules derived from Cr(pyz)$_3$ (see Supporting Information). The corresponding Cr(L)$_3$ frameworks are built in the \textit{Pm$\bar{3}$} space group and pre-relaxed with the UFF4MOF force field, and then optimized at the PBE+D3 level with a $3\times3\times3$ $k$-point mesh and a force convergence criterion of 0.04~eV~\AA$^{-1}$, keeping the cubic cell shape. Their band gaps are calculated at the HSE06 level with a $2\times2\times2$ $k$-point mesh.

\section*{Author Information}

\subsection*{Author Contributions}

The manuscript was written through contributions of all authors. This work is part of the PhD thesis of D.L-A. All authors have given approval to the final version of the manuscript.

\subsection*{Notes}

The authors declare no competing financial interest.

\section*{Acknowledgements}

The authors acknowledge financial support from the European Union (ERC-2021-StG 101042680 2D-SMARTiES), the Spanish MCIU (PID2024-162182NA-I00 2D-MAGIC), the Spanish MICINN (Excellence Unit ``María de Maeztu'' CEX2024-001467-M), and the Generalitat Valenciana (grant CIDEXG/2023/1). The calculations were performed on the HAWK cluster of the 2D Smart Materials Lab hosted by Servei d'Informàtica of the Universitat de València.

\FloatBarrier
\printbibliography

\end{document}